# Hybrid AI Content Produces a Confidence–Accuracy Inversion

**Authors:** Omer Eldadi[1,2], Gershon Tenenbaum[2], Nancy J. Cooke[3], Abraham Loeb[1]

[1]Harvard University, Cambridge, MA, USA

[2]Reichman University, Herzliya, Israel

[3]Arizona State University, Mesa, USA

*Corresponding author. Email: omer.eldadi@post.runi.ac.il

# Abstract

Artificial intelligence generates visual content indistinguishable from authentic material, yet public concern centers on fully fabricated media. We tested whether hybrid content, authentic material with one AI-replaced face, is harder to detect than wholly fabricated content and whether it distorts metacognition. 554 participants classified 27 images and videos (14,958 decisions) as real, entirely AI-generated, or hybrid. Hybrid content was the least detectable: the odds of a correct judgement were less than half those for real content ($OR = 0.47$). Critically, hybrid content inverted metacognition: type-2 sensitivity fell below chance ($AUROC = 0.37$); confidence was inversely related to accuracy. Because AI-generated content elicited comparably low accuracy yet preserved metacognition, low accuracy cannot explain the inversion. Partial authenticity, not artificiality, creates a uniquely deceptive metacognitive blind spot.

# Introduction

For the entirety of recorded history, human perceptual and reasoning systems have evolved to operate under an implicit assumption that sensory input corresponds to events, entities, and objects that actually exist (1). Humans have always produced content depicting things that never happened, such as myths, fiction, forgeries, and fabricated testimony, but in every prior case, deception operated within the limits of human production capacity: one forgery, one performance, one audience at a time, and typically required skill comparable to that required for producing the authentic version (2). Artificial intelligence (AI) has invalidated this assumption. Current AI systems produce photorealistic faces that humans rate as more trustworthy than real faces (3), generate scientific text that experts cannot distinguish from human-authored content (4-6), and synthesize video clips that replicate the appearance and mannerisms of specific individuals (7-11). The perceptual boundary between authentic and fabricated content has been breached.

In 2025, a YouTube channel began broadcasting video clips featuring what appeared to be co-author Abraham Loeb: his face, voice, and mannerisms, discussing astrophysical topics (7-9). The video clips were entirely AI-generated using deepfake technology. The channel accumulated approximately 1.4 million views before the impersonation was identified and removed by YouTube (7). No perceptual cue had triggered suspicion. These capabilities are publicly accessible and improve with each AI model generation published. A single operator with no relevant expertise can generate content indistinguishable from someone who has spent a career building theirs, across unlimited modalities, to millions, at once (12).

Research on AI detection has focused primarily on fully fabricated content: entirely synthetic faces, complete AI-generated texts, or wholly artificial images (3-6, 13). However, we propose that the most consequential form of AI deception is hybrid content: predominantly authentic material with fabricated elements embedded within it. The mechanism is straightforward. When content is entirely AI-generated, every element is unfamiliar and the perceiver may detect inconsistencies. But when content is mostly authentic such as a real photograph with one face replaced, the perceiver’s verification succeeds on the authentic components. That partial success calibrates confidence upward as the authentic elements function as epistemic anchors (14), and the fabricated elements inherit the credibility of the whole. We predicted this would produce a confidence–accuracy inversion unique to hybrid content.

To test this prediction, we manipulated faces, the stimulus class for which humans possess the most specialized perceptual architecture, including a dedicated cortical module in the fusiform face area (15-17) and expertise-tuned holistic processing mechanisms (18, 19). If the human visual system’s most specialized capacity fails to detect AI manipulation when embedded within authentic context, detection of hybrid content in domains without comparable dedicated architecture (such as text, data, code and audio) is unlikely to succeed.

## Research Transparency Statement

### *General Disclosures*

Conflicts of interest: All authors declare no conflicts of interest.

Funding: This research received no external funding.

Artificial intelligence: AI-generated and hybrid stimuli were created with Google Flow as part of the experimental design. AI-assisted tools were not used in manuscript preparation.

Ethics: This research received approval from the Institutional Review Board of the School of Psychology, Reichman University (ID: P_2026106). All participants provided informed consent and were debriefed on completion.

### Study Disclosures.

Preregistration: No aspects of the study were preregistered.

Materials: All study materials, including all 27 stimuli and verbatim survey wording, are publicly available (https://doi.org/10.17605/OSF.IO/PRWYU).

Data: All primary data are publicly available (https://doi.org/10.17605/OSF.IO/PRWYU).

Analysis scripts: All analysis scripts are publicly available (https://doi.org/10.17605/OSF.IO/PRWYU).

# Method

## Design and Sampling Frame

The study used a within-subjects design in which all participants evaluated stimuli from three content conditions (Real, AI-generated, Hybrid) across two modalities (Image, Video clip). The primary dependent variables were detection accuracy (correct/incorrect classification of content type) and confidence (0–100%). The study was administered online via Qualtrics.

## Participants

A total of 554 participants were recruited via digital channels (a Medium blog, YouTube, the X/Twitter platform, and WhatsApp) between 20 and 30 March 2026. Sample size was determined by the number of complete responses received during the fixed recruitment window rather than by an a priori power analysis; with 4,986 trials per condition, the resulting 95% credible intervals on the primary odds ratios were narrow (widths of 0.07 to 0.10), indicating high precision for the effects of interest. The sample comprised 391 men (70.58%), 154 women (27.80%), 4 non-binary individuals (0.72%) and 5 who preferred not to say (0.90%); mean age 60.21 years ($SD = 13.84$). Educational attainment was high: 42.42% held graduate or professional degrees, 33.03% bachelor's degrees, 20.76% secondary education or lower, and 3.79% preferred not to say. Self-rated scientific engagement (5-point scale) was 20.94% "extremely", 44.58% "very", 30.69% "moderately", 3.07% "slightly" and 0.72% "not at all". Participants spanned 51 countries; the largest contingents were the United States (48.01%), United Kingdom (6.14%), Canada (5.60%) and Australia (4.15%). No participants or trials were excluded; all 554 complete responses (14,958 observations) were analysed. The study was approved by the Institutional Review Board of the School of Psychology, Reichman University (P_2026106); all participants provided informed consent.

## Stimuli

Each participant viewed 27 stimuli (18 images, 9 video clips) in individually randomized order (Qualtrics block randomizer). Images comprised three group sizes (1-, 2-, 6-person) with two exemplars each, yielding 6 real, 6 AI-generated and 6 hybrid images; video clips yielded 3 per condition. Fully AI-generated images and clips were produced with Google Flow. For the hybrid condition, only the central face was replaced with an AI-generated face, preserving the authentic background, body, clothing and environment (Fig. S1). This manipulation targets face perception specifically: embedding a fabricated face within an otherwise authentic context creates the partial-authenticity configuration central to the epistemic-anchoring account we evaluate. All stimuli depicted ordinary activities (e.g., reading, socializing, exercising) with clearly visible faces, so that detection relied on perceptual rather than semantic cues.

## Measures and procedure

After accessing the survey via a shared link, participants provided informed consent. The consent form described the study as an investigation of how people evaluate visual and video content; no mention was made of AI-generated material, to avoid priming detection. Participants reported demographics (country, age, gender, education, scientific engagement), then viewed all 27 stimuli in individually randomized order. After each stimulus they classified the content (“Entirely real”, “A mix of real and AI-generated”, or “Entirely AI-generated”) and rated confidence on an 11-point scale (0–100% in 10% steps); per-stimulus decision time was logged automatically. Stimuli were shown at full resolution; images were static and video clips played embedded in the survey page, with no time limit on viewing or responding. After the 27 trials participants completed a single AI-attitudes item, and were then fully debriefed, including disclosure of which specific stimuli were AI-manipulated. Median duration was approximately 15 minutes.

Data were collected online using Qualtrics fraud-detection features duplicate-submission and bot-detection flags were enabled, and no responses were flagged. Per-stimulus decision times were logged, and median completion time was approximately 15 minutes. The task contained no open-text items, so large language models offered respondents no completion advantage, and only complete 27-trial protocols were analysed.

## Statistical analysis

Detection accuracy (14,958 binary observations) was modelled with generalized linear mixed models (binomial, logit link) with crossed random intercepts for participant and stimulus. Because the maximum-likelihood fit returned a non-positive-definite Hessian, the primary and confound-adjusted models were estimated with a Bayesian mixed GLM (variational inference, default weakly-informative normal priors on fixed effects and half-normal priors on random-effect standard deviations); fixed effects are reported as posterior means with 95% credible intervals (CrI) and odds ratios. Secondary robustness analyses (number of people, demographic moderators, decision time) used frequentist mixed models and are reported as F-tests. The confidence–accuracy relationship was tested with a linear mixed model (confidence ~ content type × accuracy, participant random intercept). Metacognitive sensitivity was indexed per participant per condition by the area under the type-2 ROC curve (26) and the Goodman–Kruskal gamma correlation between confidence and accuracy (27); type-2 AUROC is anchored at 0.5 under chance, so a below-chance value cannot be produced by low first-order accuracy alone (28, 29).

Conditions were compared on participant-matched estimates. Signal-detection indices ($d'$, $c$) were computed per participant with log-linear correction for all three pairwise discriminations, taking the more-synthetic member of each pair as the signal. Item-level inversion was examined by regressing a per-stimulus inversion index on difficulty and a hybrid indicator. Misclassification was tested with Pearson’s $\chi^2$. Analyses used IBM SPSS Statistics 31.0.2.0 and Python (statsmodels, scipy); Full dataset, stimuli, and data analyses are publicly available at https://osf.io/prwyu/.

# Results

## Detection accuracy is poor for all content and worst for hybrids

Participants ($N = 554$; mean age 60.21 years; 70.58% male; 75.45% holding a bachelor’s degree or higher) classified each of 27 stimuli as entirely real, entirely AI-generated, or a mix of the two (14,958 decisions; full demographics in Method). We modelled detection accuracy with a Bayesian generalized linear mixed model (binomial, logit link) with crossed random intercepts for participant and stimulus; the Bayesian estimator was adopted because the maximum-likelihood fit produced a non-positive-definite Hessian (see Methods).

Accuracy was low throughout and lowest for hybrid content. Observed accuracy was 40.23% for real, 34.72% for AI-generated, and 23.93% for hybrid content (Fig. 1). Relative to real content, the odds of correct detection were reduced for AI-generated content (OR = 0.78, 95% credible interval (CrI) [0.73, 0.83]) and approximately halved for hybrid content (OR = 0.47, 95% CrI [0.44, 0.51]). In a direct comparison, hybrid content was detected at 0.61 times the odds of fully AI-generated content (95% CrI [0.57, 0.65]), confirming hybrids as the least detectable category.

## The hybrid deficit is robust to modality and group size

The content type × modality interaction was reliable ($\chi^2(2) = 159$, $p < .001$). AI-generated content was far more detectable as video (48.19%) than as images (27.98%), a large interaction effect (AI × video OR = 2.77, 95% CrI [2.51, 3.05]) consistent with visible temporal artefacts in current AI video. Hybrid content, by contrast, was similarly undetectable across images (24.16%) and video (23.47%), and its video interaction was negligible (hybrid × video OR = 1.12, 95% CrI [1.00, 1.25]). Real content gained no detectability from video; it was in fact slightly lower as video (37.12%) than as images (41.79%; video OR = 0.86, 95% CrI [0.81, 0.91]). The modality benefit was therefore specific to fully AI-generated content. Because the three conditions were not matched on depicted scene, we asked whether the hybrid deficit survived adjustment for the structured stimulus dimensions that were controlled. Adding modality and number of people depicted left the hybrid coefficient essentially unchanged (adjusted OR = 0.47, 95% CrI [0.44, 0.51]). At the item level, hybrid content was the lowest, or tied for lowest, in 7 of the 9 matched (modality × group-size × exemplar) stimulus sets; in the remaining two, AI-generated content was marginally lower or tied (per-stimulus values in Fig. 2, Tables S1–S2).

## Participants cannot perceptually separate the categories

Signal-detection analysis (log-linear corrected, computed per participant) confirmed near-floor perceptual discriminability for every pairwise comparison. Treating the more-synthetic member of each pair as the signal, sensitivity was negligible: real versus AI ($d' = 0.08$, 95% CI [0.02, 0.13]; small but statistically reliable) and real versus hybrid ($d' = -0.17$ $[-0.22, -0.13]$) and AI versus hybrid ($d' = 0.14$ [0.09, 0.20]; Fig. 3). Across all comparisons the response criterion was shifted toward ‘real’ ($c > 0$), a default-to-authentic bias. Strikingly, stimuli were judged 'entirely real' more often when they were hybrid (46.63%) than when they were genuinely real (40.23%) or AI-generated (37.55%), $\chi^2(4) = 89.74$, $p < .001$. Participants endorsed fabricated hybrids as authentic more readily than they correctly recognized real images, a potential signature of epistemic anchoring.

## Hybrid content inverts the confidence–accuracy relationship

We next tested whether confidence tracked accuracy. A linear mixed model predicting confidence from content type, accuracy, and their interaction (participant random intercept) revealed a significant content type × accuracy interaction, $F(2, 14459.49) = 164.18$, $p < .001$. For real and AI-generated content, participants were more confident when correct than incorrect (real: 64.02 vs 61.46, $\Delta = +2.56$; AI: 69.39 vs 60.57, $\Delta = +8.82$). For hybrid content the pattern reversed: confidence was higher when participants were wrong (64.77) than when right (54.99, $\Delta = -9.78$). All three within-condition differences were reliable ($p < .001$), but only hybrid was inverted (Fig. 4). The authentic context did not merely impair detection; it generated false confidence in erroneous judgements.

## Metacognitive sensitivity falls below chance for hybrids

A confidence–accuracy reversal could, in principle, be an arithmetic by-product of very low accuracy. To rule this out we computed type-2 sensitivity (the area under the type-2 ROC curve), which quantifies how well confidence discriminates correct from incorrect responses and is anchored at 0.5 under chance performance, so a below-chance value cannot be produced by low first-order accuracy alone. Metacognition was above chance for real (AUROC = 0.54, 95% CI [0.52, 0.57]) and AI-generated content (0.58 [0.56, 0.61]) but fell significantly below chance for hybrid content (0.37 [0.34, 0.39], $p < .001$; Fig. 5); the Goodman–Kruskal gamma correlation between confidence and accuracy was likewise negative for hybrids only ($\gamma = -0.36$). Participant-matched contrasts confirmed lower metacognition for hybrid than for real ($\Delta\text{AUROC} = -0.17$, $t(411) = -9.20$, $p < .001$) or AI content ($-0.22$, $t(389) = -12.90$, $p < .001$). Decisively, AI-generated and hybrid content elicited comparably low detection accuracy (27.98% versus 24.16% for images), yet only hybrid content inverted metacognition; so low accuracy cannot be the cause. The deficit is specific to partial authenticity.

## The inversion is not explained by stimulus difficulty

As a second, item-level check, we computed for each stimulus its difficulty (percentage correct) and an inversion index (mean confidence when wrong minus when right; positive values indicate inversion). Regressing the inversion index on difficulty and a hybrid indicator, hybrid content added +11.27 points of inversion beyond what difficulty predicted ($p < .001$), while difficulty itself contributed weakly ($b = -0.28$, $p = .003$). The inversion is a property of hybrid content, not of difficulty per se.

## Discussion

Across 14,958 judgements, hybrid AI content (authentic material with a single fabricated element) defeats human detection more thoroughly than fully AI-generated content and produces a qualitatively different failure: an inversion of the normal relationship between confidence and accuracy. The inversion is the central result. Expressed as type-2 sensitivity, hybrid metacognition fell below chance, meaning that a participant’s confidence was, if anything, a counter-indicator of correctness. Because AI-generated content yielded comparably low accuracy without inverting metacognition, the effect cannot be reduced to task difficulty; it is specific to content that is mostly, but not entirely, real.

This phenomenon is distinct from classical overconfidence. The overconfidence literature describes people overestimating their abilities or the precision of their knowledge, a broadly global mis-calibration (20, 21, 22). What we observe is narrower and, in a sense, more insidious: confidence is selectively misdirected by a feature of the stimulus. The authentic context does not raise confidence uniformly; it raises confidence precisely on the trials where the participant is wrong. The result is a within-task reversal in which certainty is highest where it is least warranted. This pattern aligns with reports that people cannot detect deepfakes yet believe they can (23), but goes further by showing that the miscalibration is generated by the structure of the content itself.

We interpret the inversion through epistemic anchoring (14): when verification succeeds on a stimulus’s many authentic components (background, body, clothing, environment), the resulting confidence generalizes to the whole, including the fabricated face. A reasonable objection is that genuinely real content contains the same authentic anchors, so anchoring alone cannot explain why hybrids are judged ‘real’ more often than reals. The reconciliation lies in the face itself. AI-generated faces are rated as more trustworthy and more typical than real faces (3); a hybrid therefore pairs an authentic scene with a face that is, if anything, hyper-conforming to expectations, so the combined stimulus can exceed real content on the very cues observers use to authenticate. We emphasize that anchoring remains an interpretation rather than a demonstrated cause: isolating it requires stimuli in which scene content is held constant while authenticity is manipulated, a design we identify as the essential next step.

Our choice of faces is a deliberate strength rather than a limitation. Faces are simultaneously the domain of greatest human perceptual expertise (15–19) and one of the domains where generative models perform best. A failure here is therefore a conservative bound: if the most specialized human capacity cannot detect a fabricated face embedded in authentic context, detection in domains lacking dedicated perceptual machinery such as text, audio, tabular data, code, is unlikely to fare better. Whether the confidence–accuracy inversion generalizes to those domains is an open empirical question.

The modality comparison carries a forward-looking warning. Fully AI-generated video was the most detectable stimulus class, almost certainly because current systems leave temporal artefacts. That advantage did not extend to hybrid video, which was as undetectable as hybrid images. As video generation improves and those artefacts disappear, the transient human advantage for fully synthetic video will erode, leaving the hybrid vulnerability exposed.

Several limitations temper these conclusions. Most importantly, the three conditions were not matched on depicted scene; although the hybrid deficit survived adjustment for modality and group size and held across most matched sets, only stimuli in which content is held constant across conditions can fully isolate authenticity from topic, and we did not collect them here. The sample, recruited through science-oriented social media, was highly educated and predominantly male; rather than a conservative test this may be a vulnerable one, as detection of AI-generated content declined with age. Stimuli depicted unfamiliar individuals, leaving open whether familiarity moderates the effect. The study was not preregistered, and per-participant metacognitive estimates rest on nine trials per condition, which we mitigate by aggregation and participant-matched contrasts. We report all measures and analyses.

These results reframe the practical problem posed by synthetic media (24). Public attention and detection tooling concentrate on the wholly fabricated, but the partially authentic is both harder to detect and accompanied by misplaced certainty. Automated detection offered no easy escape: in an exploratory benchmark, three open-source detectors also failed on hybrid images (22.22% correct) and were no better than participants on fully AI-generated images (Fig. S2). Future work should test content-matched stimuli in a preregistered design, extend the paradigm beyond faces, and ask whether metacognitive calibration for hybrid content can be trained (25). The most urgent implication is for the individual perceiver: the content most likely to deceive is also the content about which people feel most sure, a blind spot that is invisible from the inside.

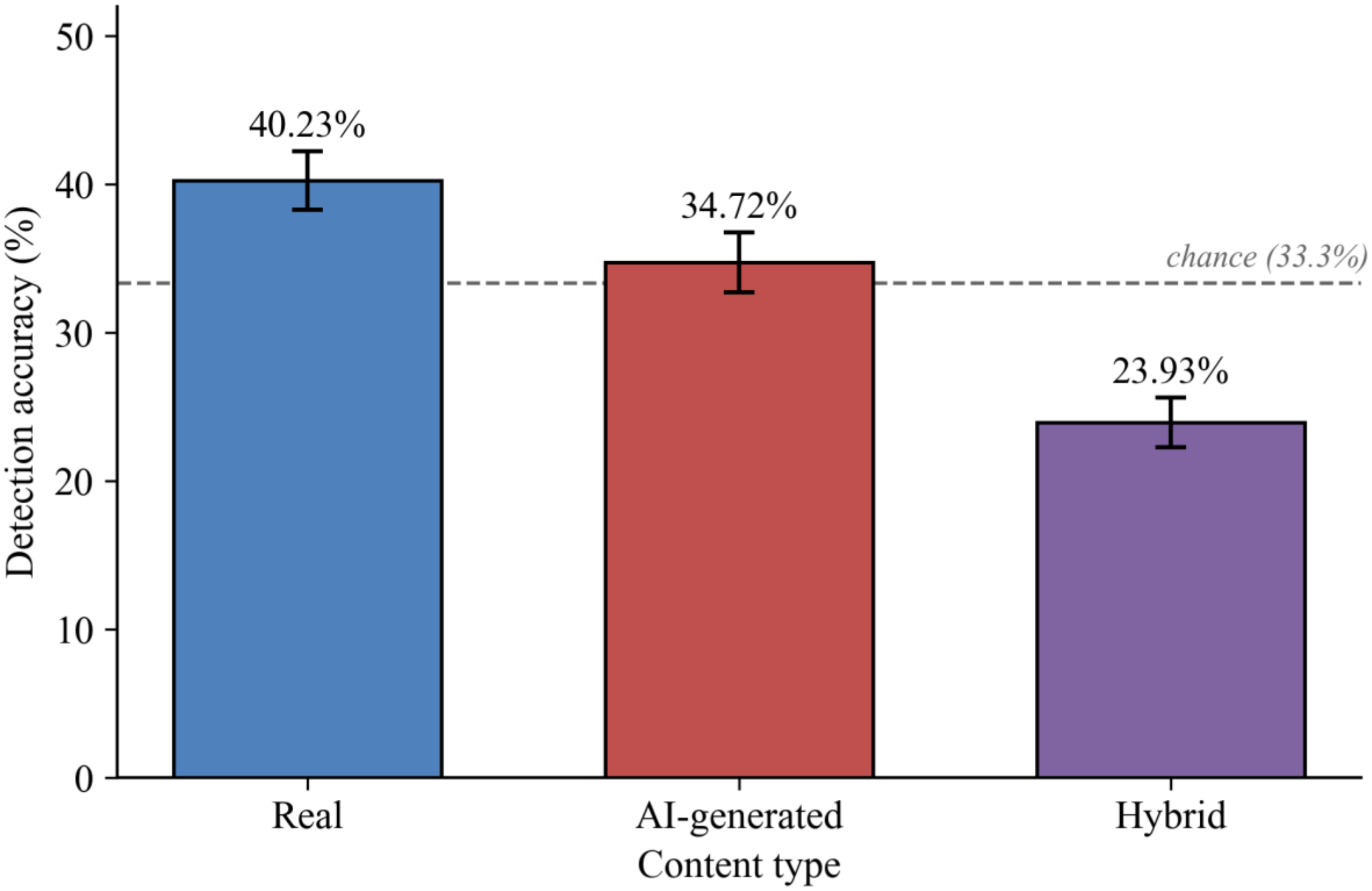

**Fig. 1.** Detection accuracy (%) by content type. Bars show observed accuracy (percentage of correct classifications); error bars are 95% confidence intervals across participants. The dashed line marks the 33.33% chance level. In a Bayesian GLMM (binomial, logit link) with crossed participant and stimulus random intercepts, detection was lower for AI-generated ($OR = 0.78$, 95% CrI [0.73, 0.83]) and approximately halved for hybrid content ($OR = 0.47$, 95% CrI [0.44, 0.51]) relative to real content.

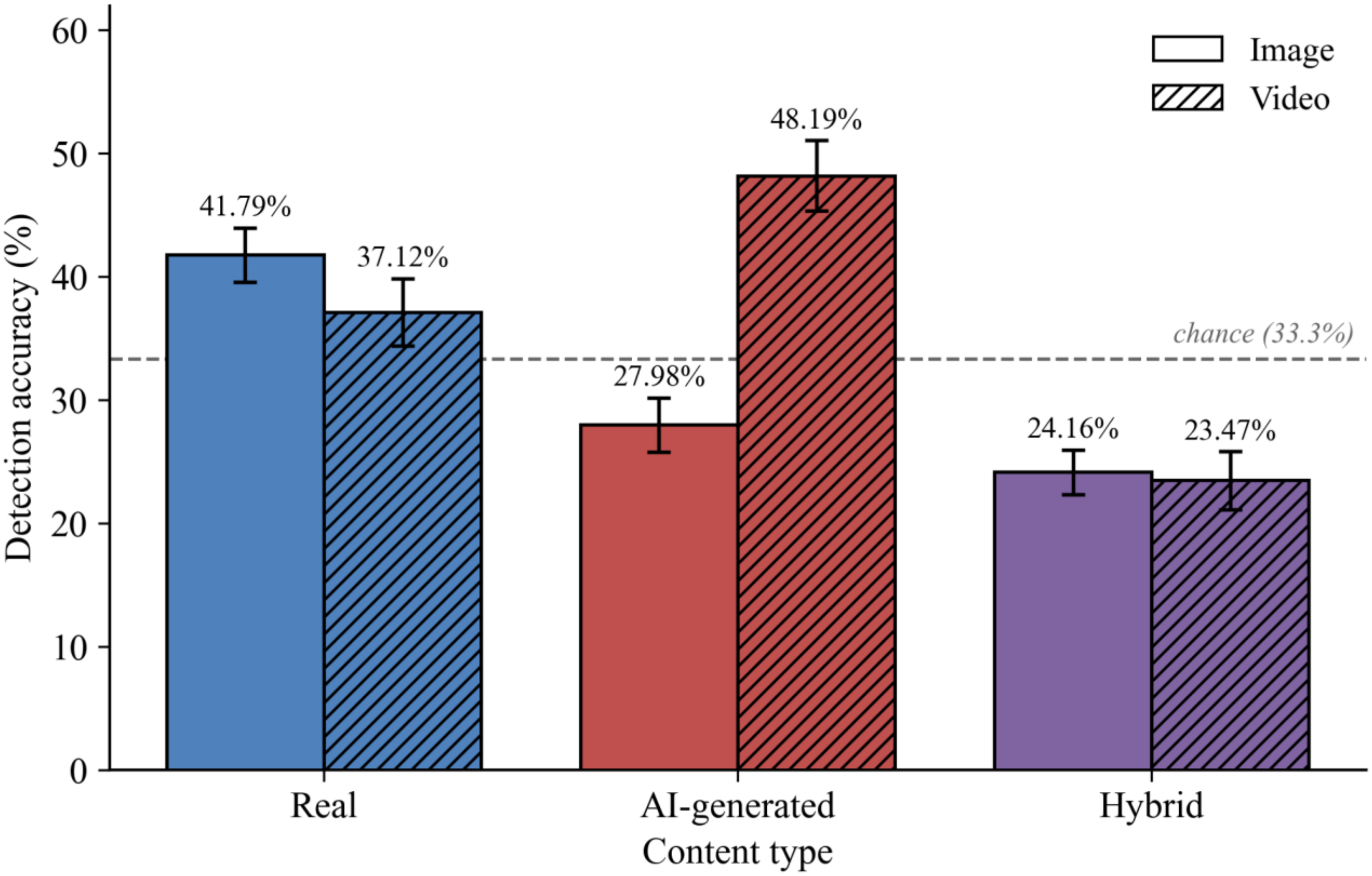

**Fig. 2.** Detection accuracy (%) by content type and modality. Bars show observed accuracy (percentage of correct classifications); error bars are 95% confidence intervals across participants. Solid bars, images; hatched bars, video. The dashed line marks the 33.33% chance level. The content type × modality interaction was reliable: AI-generated content was far more detectable as video (48.19%) than as images (27.98%; AI × video OR = 2.77, 95% CrI [2.51, 3.05]), whereas real and hybrid content gained no detectability from video. Estimates are from a Bayesian GLMM (binomial, logit link) with crossed participant and stimulus random intercepts.

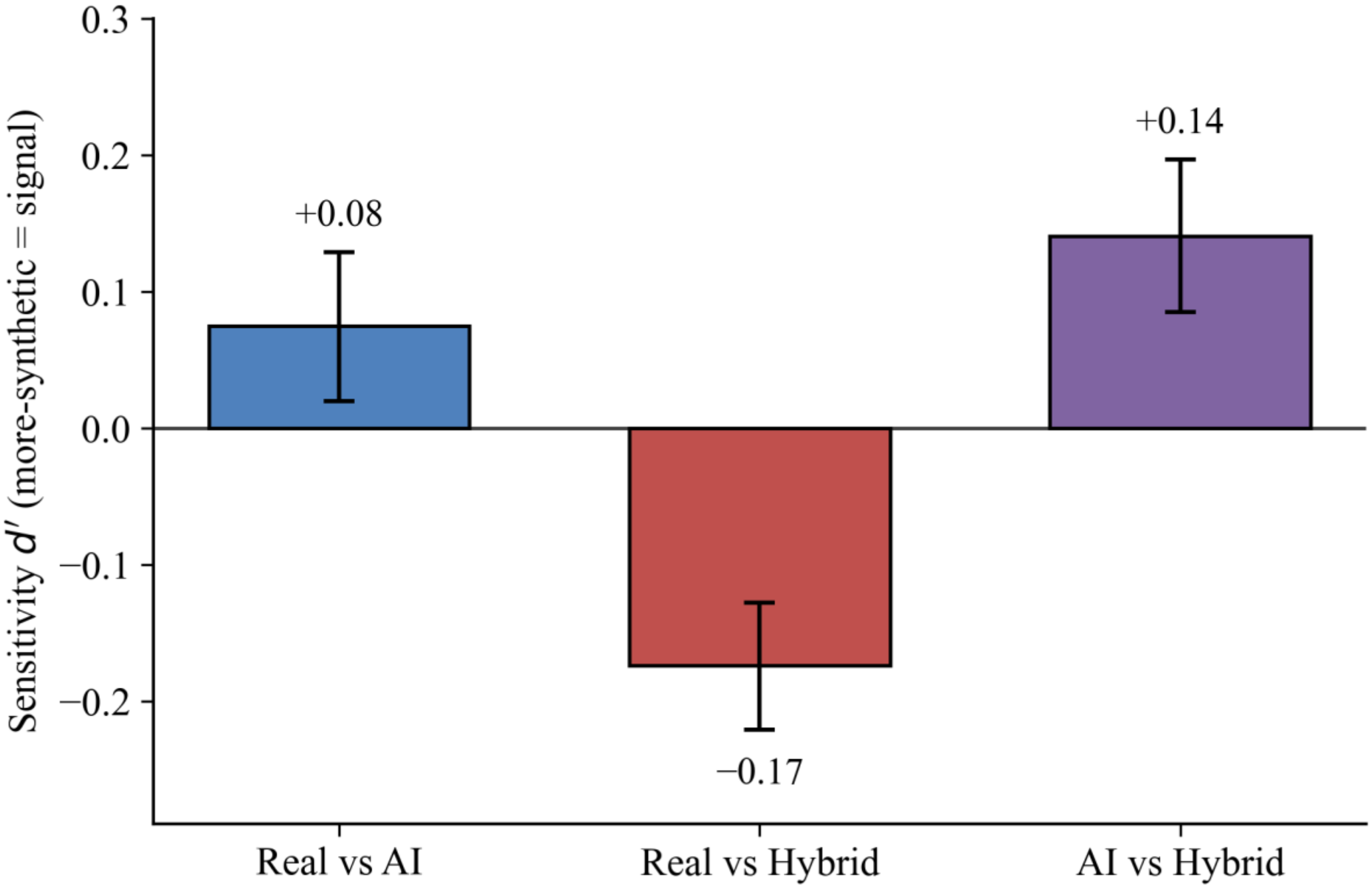

**Fig. 3.** Pairwise discriminability ($d'$). Signal-detection sensitivity for each pairwise discrimination (log-linear corrected, per participant; the more-synthetic member is the signal). Values lie near the floor of discriminability; the negative real-versus-hybrid value indicates hybrids were judged 'entirely real' more often than genuine real images. Error bars are 95% CIs.

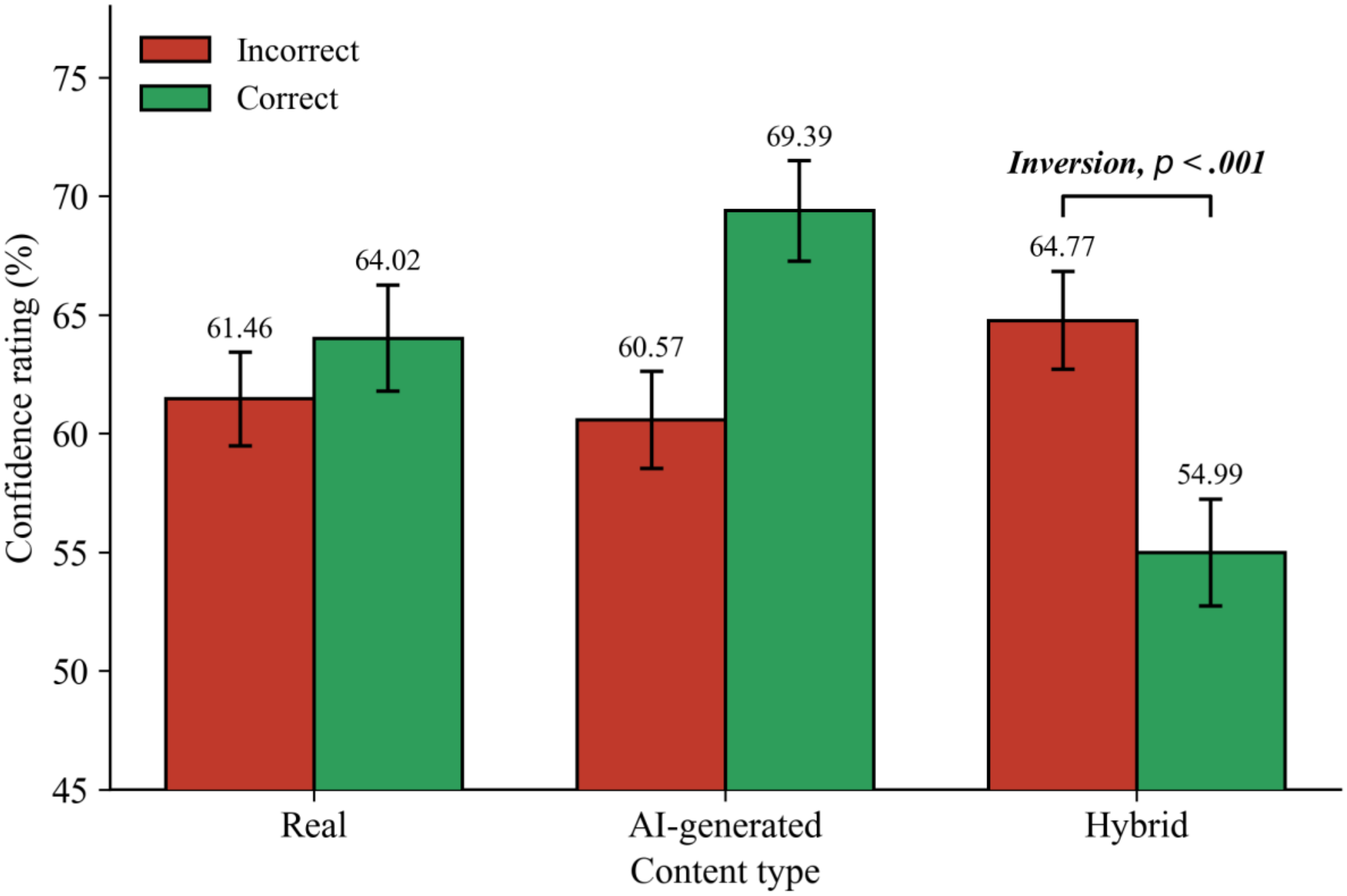

**Fig. 4.** Confidence–accuracy inversion by content type. Mean confidence by content type and response correctness; error bars are 95% CIs across participants. For real and AI-generated content, confidence is higher when correct; for hybrid content the relationship reverses, with participants more confident when wrong.

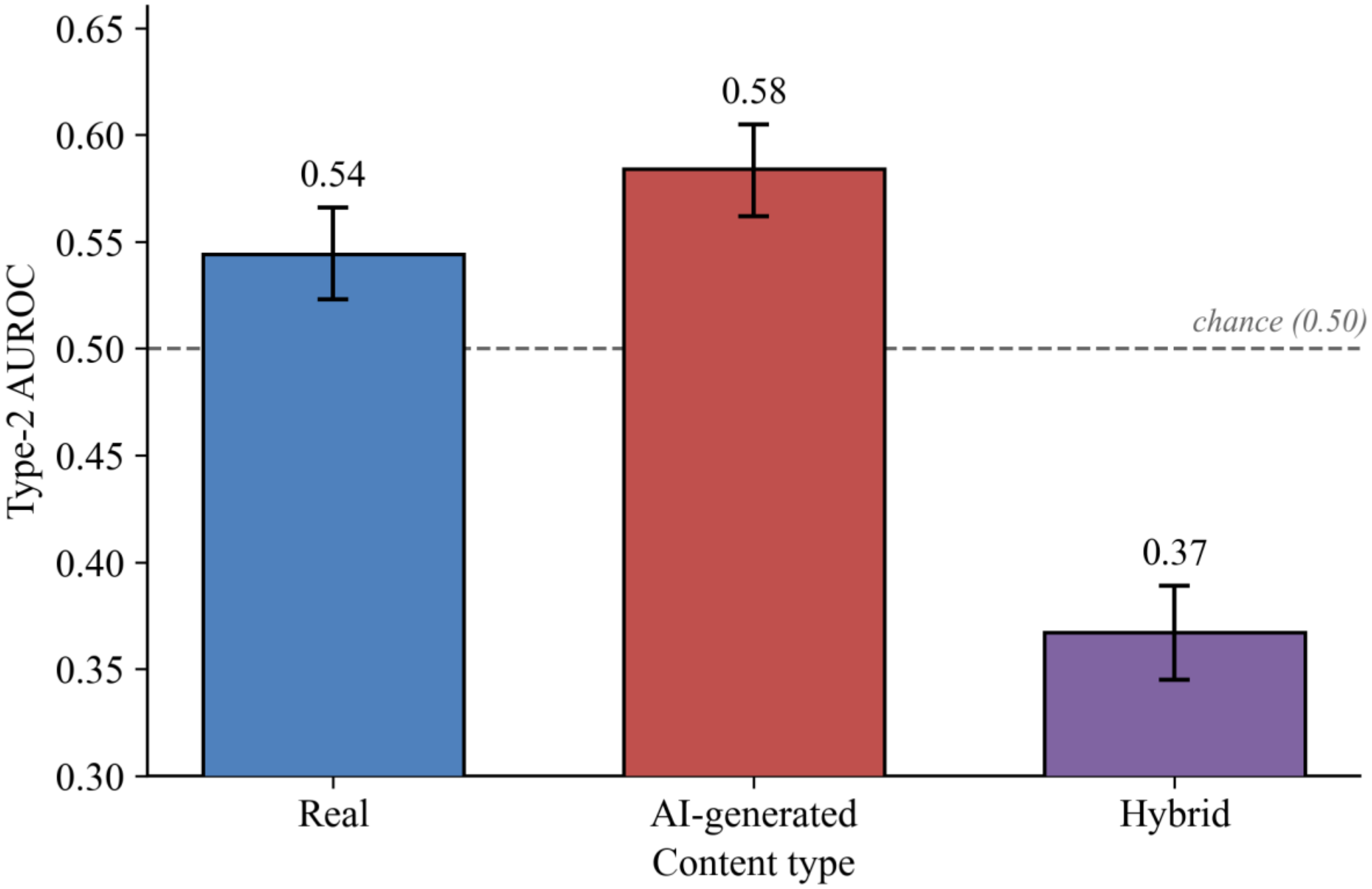

**Fig. 5.** Metacognitive sensitivity (type-2 AUROC). Type-2 AUROC by content type; error bars are 95% CIs. The dashed line marks chance (0.50). Hybrid content falls below chance, so confidence is inversely related to correctness, whereas real and AI-generated content lie above chance.

# Supplementary Materials for

## Hybrid AI Content Produces a Confidence–Accuracy Inversion

Authors: Omer Eldadi[1,3], Gershon Tenenbaum[1], Nancy J. Cooke[2], Abraham Loeb[3]
Corresponding author. Email: omer.eldadi@post.runi.ac.il

**The PDF file includes:**

Supplementary results
Figs. S1 to S2
Table S1 to S8

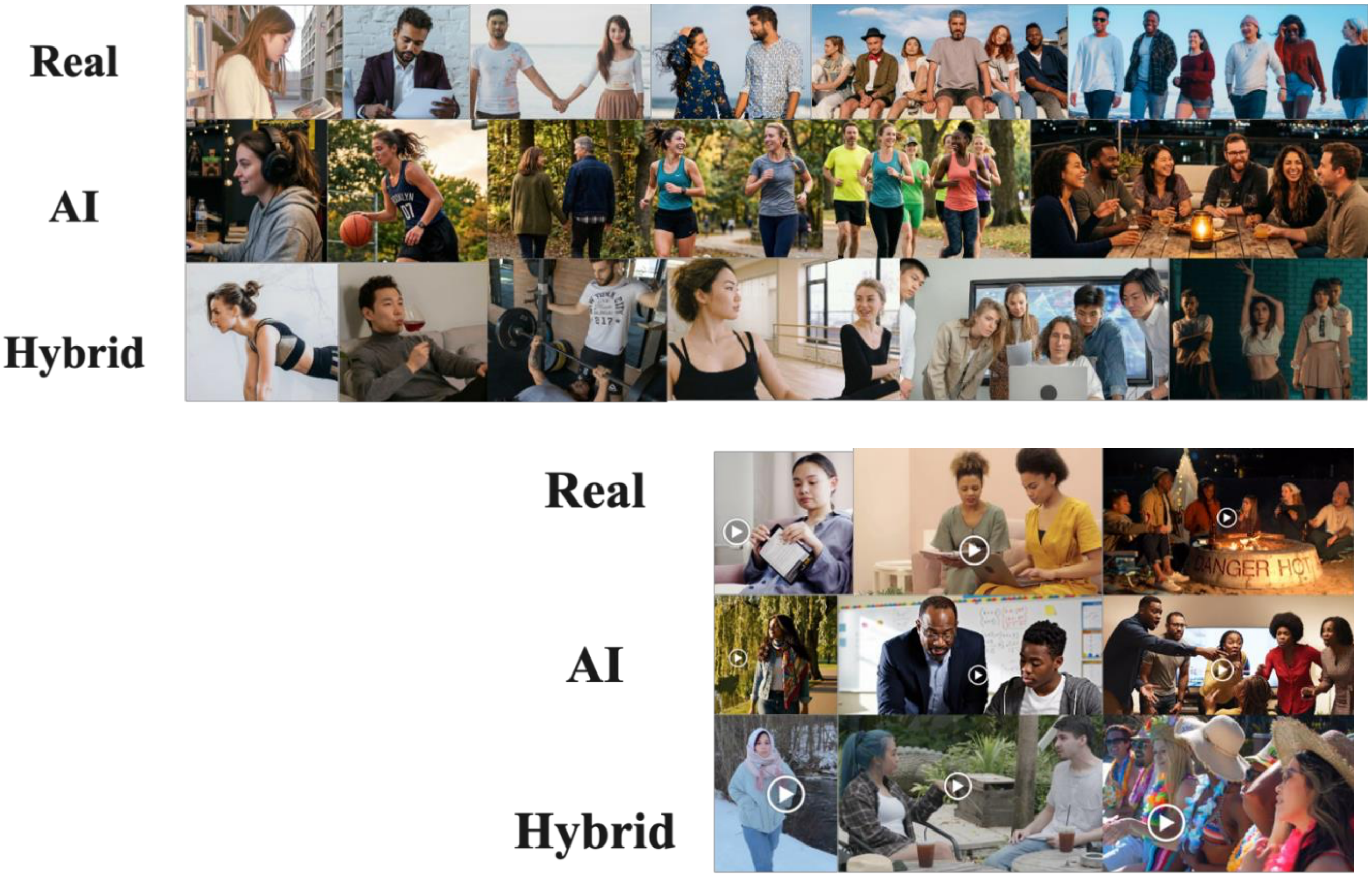

**Fig. S1.** All stimuli by condition. Rows 1–3, image stimuli: real, AI-generated, hybrid (1-, 2-, 6-person; two image exemplars each). Rows 4–6, video-clip stimuli (one clip per group size). All stimuli were presented in individually randomized order.

# Supplementary results

**Table S1.** Observed Image Detection Accuracy (% correct) by matched set. $N = 554$ per stimulus.

| Image set | Real % | AI % | Hybrid % | Least detected |
|---|---|---|---|---|
| 1-person (a) | 59.93 | 21.48 | 18.77 | Hybrid |
| 1-person (b) | 35.38 | 38.27 | 22.02 | Hybrid |
| 2-person (a) | 21.48 | 25.09 | 21.48 | Hybrid (tied) |
| 2-person (b) | 57.94 | 22.56 | 23.29 | AI |
| 6-person (a) | 42.42 | 24.37 | 28.52 | AI |
| 6-person (b) | 33.57 | 36.10 | 30.87 | Hybrid |

**Table S2.** Observed Video-clip Detection Accuracy (% correct) by matched set. $N = 554$ per stimulus. Hybrid was the lowest, or tied for lowest, in 7 of the 9 sets across S1–S2.

| Video set | Real % | AI % | Hybrid % | Least detected |
|---|---|---|---|---|
| 1-person | 35.92 | 54.33 | 22.38 | Hybrid |
| 2-person | 30.87 | 34.66 | 24.37 | Hybrid |
| 6-person | 44.58 | 55.60 | 23.65 | Hybrid |

**Table S3.** Classification confusion matrix. Classification distribution: count (row %). Correct cells are the diagonal (Real→Real, AI→AI, Hybrid→Mix). $\chi^2(4) = 89.74$, $p < .001$.

| True content | Resp: Real | Resp: Mix | Resp: AI | Total |
|---|---|---|---|---|
| Real | 2006 (40.23%) | 1316 (26.39%) | 1664 (33.37%) | 4986 |
| AI-generated | 1872 (37.55%) | 1383 (27.74%) | 1731 (34.72%) | 4986 |
| Hybrid | 2325 (46.63%) | 1193 (23.93%) | 1468 (29.44%) | 4986 |
| **Total** | **6203 (41.47%)** | **3892 (26.02%)** | **4863 (32.51%)** | **14958** |

## Signal detection analysis

Signal detection analysis decomposed detection performance into perceptual sensitivity and response bias. With the more-synthetic member of each pair as the signal (log-linear corrected, per participant), discriminability was near the floor for every comparison: real versus AI $d' = 0.08$ (95% CI $[0.02, 0.13]$), real versus hybrid $d' = -0.17$ ($[-0.22, -0.13]$), and AI versus hybrid $d' = 0.14$ ($[0.09, 0.20]$). The response criterion was positive (biased toward ‘real’) throughout. Real-versus-hybrid sensitivity was negative, reflecting that hybrid stimuli were classified ‘entirely real’ more often than genuine reals (Table S4).

**Table S4.** Signal detection analysis: all three pairwise discriminations. All $d'$ values lie near the floor of discriminability. Positive $c$ indicates bias toward classifying content as "real." Log-linear correction applied.

| Discrimination | $d'$ | 95% CI | $p$ | criterion $c$ |
| --- | --- | --- | --- | --- |
| Real vs AI | 0.08 | [0.02, 0.13] | .008 | 0.30 |
| Real vs Hybrid | −0.17 | [−0.22, −0.13] | $< .001$ | 0.18 |
| AI vs Hybrid | 0.14 | [0.09, 0.20] | $< .001$ | 0.50 |

## Content type × number of people

To test whether the number of people depicted in the stimulus moderated the content type effect, a GLMM (binomial, logit link) with content type, number of people (1, 2, 6), and their interaction as fixed effects and stimulus as a random intercept was fitted. Neither the main effect of number of people, $F(2, 14949) = 0.92$, $p = .400$, nor the content type × number of people interaction, $F(4, 14949) = 0.36$, $p = .835$, was significant (Table S5). We found no evidence that group size moderated the hybrid detection deficit.

**Table S5.** Content Type × Number of People: GLMM Fixed Effects.

| Source | F | df1 | df2 | $p$ | $R^2m$ | ICC |
|---|---|---|---|---|---|---|
| Content type | 5.22 | 2 | 14949 | .005 | | |
| Number of people | 0.92 | 2 | 14949 | .400 | | |
| Content type × Number of people | 0.36 | 4 | 14949 | .835 | | |
| **Model summary** | | | | | .026 | .051 |

## Demographic moderators

Four separate GLMMs tested whether age, gender, education, or science engagement moderated the content type effect on detection accuracy (Table S6). Although age and gender produced significant interactions with content type, the content type main effect remained significant in all four models (all $p \leq .015$), confirming that the hybrid detection deficit is robust across demographic subgroups. The age × content type interaction reflected declining AI-generated content detection with increasing age ($\beta = -.019$, $p < .001$), whereas hybrid detection accuracy was unrelated to age ($\beta = .004$, $p = .188$).

**Table S6.** Demographic Moderators of Detection Accuracy: GLMM Fixed Effects. Each model is a separate GLMM (binomial, logit link, stimulus random intercept). Age = continuous covariate; gender = categorical (4 levels); education and science engagement = ordinal covariates. $R^2m$ = marginal pseudo-$R^2$; ICC = intraclass correlation for stimulus

| Effect | F | df1 | df2 | $p$ | $R^2m$ | ICC |
| --- | --- | --- | --- | --- | --- | --- |
| **Model 1: Content type × Age** | | | | | | |
| Content type | 20.17 | 2 | 14952 | <.001 | | |
| Age | 33.76 | 1 | 14952 | <.001 | | |
| Content type × Age | 30.09 | 2 | 14952 | <.001 | .032 | .045 |
| **Model 2: Content type × Gender** | | | | | | |
| Content type | 4.17 | 2 | 14946 | .015 | | |
| Gender | 1.27 | 3 | 14946 | .284 | | |
| Content type × Gender | 14.71 | 6 | 14946 | <.001 | .032 | .035 |
| **Model 3: Content type × Education** | | | | | | |
| Content type | 6.11 | 2 | 14943 | .002 | | |
| Education | 0.48 | 4 | 14943 | .754 | | |
| Content type × Education | 2.04 | 8 | 14943 | .038 | .022 | .035 |
| **Model 4: Content type × Science engagement** | | | | | | |
| Content type | 7.90 | 2 | 14943 | <.001 | | |
| Science engagement | 0.23 | 4 | 14943 | .923 | | |
| Content type × Science engagement | 2.26 | 8 | 14943 | .021 | .022 | .035 |

## Decision time

A linear mixed model predicting decision time from content type, accuracy, and their interaction (participant random intercept) revealed no significant effects (all $p > .30$; Table S7). The high ICC (.697) reflects individual differences in response speed unrelated to content type or accuracy, consistent with confident misjudgment rather than hasty responding.

**Table S7.** Decision Time Analysis. LMM predicting decision time (seconds) from content type, accuracy, and their interaction, with participant random intercept. $R^2m$ = marginal pseudo-$R^2$; ICC = intraclass correlation for participant.

| Source | F | Num df | Den df | $p$ | $R^2m$ | ICC |
|---|---|---|---|---|---|---|
| Content type | 1.18 | 2 | 14696.81 | .307 | | |
| Accuracy | 0.05 | 1 | 14940.08 | .828 | | |
| Content type × Accuracy | 0.09 | 2 | 13803.32 | .917 | | |
| **Model summary** | | | | | <.001 | .697 |

## AI role attitudes: complementation vs. replication

Responses were collapsed into three categories: replication (scores 1–2), balanced (3), and complementation (scores 4–5). A chi-square goodness-of-fit test revealed that response proportions departed significantly from a uniform distribution, $\chi^2(2, N = 554) = 421.37$, $p < .001$. A total of 402 participants (72.56%) believed AI should primarily do what humans cannot, whereas only 17 (3.07%) favored AI imitating human abilities; 135 (24.37%) endorsed both goals equally. This distribution indicates strong preference for AI as a complement to, rather than replication of, human capabilities.

**Table S8**. Verbatim Question Wording for All Survey Items

| Section | Verbatim Wording | Response Format | Response Options |
| --- | --- | --- | --- |
| Demographics | In which country do you currently reside? | Dropdown menu | List of countries |
| Demographics | How old are you? | Open text entry | Numeric input |
| Demographics | How do you describe yourself? | Single select | Male; Female; Non-binary / third gender; Prefer not to say |
| Demographics | What is the highest level of education you have completed? | Single select | Graduate or professional degree (MA, MS, MBA, PhD, Law Degree, Medical Degree etc); University bachelor’s degree; Secondary; Primary; Prefer not to say |
| Demographics | How would you describe your level of engagement with science-related topics? | Single select | Extremely engaged; Very engaged; Moderately engaged; Slightly engaged; Not engaged at all |
| Stimulus evaluation | Please look at the image below and answer the two questions | *Prompt displayed above each stimulus* | — |
| Stimulus evaluation | This content is... | Single select | Entirely AI-generated; A mix of real and AI-generated; Entirely real |
| Stimulus evaluation | How certain are you from 0% (not at all certain) to 100% (completely certain)? | Single select | 0 (not at all certain); 10%; 20%; 30%; 40%; 50%; 60%; 70%; 80%; 90%; 100% (completely certain) |
| AI Role attitudes | What should be the primary goal of artificial intelligence development? For example, AI could imitate human abilities such as writing, creating art, and holding conversations — or it could focus on doing things humans cannot, such as processing millions of data points, working in extreme environments, or detecting invisible patterns | Single select | AI should imitate what humans do; AI should mostly imitate human abilities; Both equally: Imitate human abilities and do things humans cannot; AI should mostly do what humans cannot; AI should do what humans cannot |

# Human versus machine detection

We benchmarked three open-source AI-image detectors (Organika/sdxl-detector, umm-maybe/AI-image-detector and Nahrawy/AIorNot) on the 18 image stimuli, scoring a detector as correct when it labelled a real image authentic and an AI-generated or hybrid image as containing AI. Averaged across detectors, machine accuracy was 72.22% for real, 16.67% for AI-generated and 22.22% for hybrid content (Fig. S2). Two features parallel the human data. First, the detectors were strongly biased toward ‘real’: they identified most authentic images correctly but flagged few synthetic ones. Second, and most important here, hybrid content defeated the machines almost exactly as it defeated humans (22.22% versus 24.16%). The detectors were in fact less accurate than humans on fully AI-generated images (16.67% versus 27.98%), so off-the-shelf automated detection did not surpass, let alone resolve, human limitations, and offered no protection for partially authentic content. This benchmark is exploratory (18 images; three detectors) and situates the human findings rather than evaluating detector performance comprehensively.

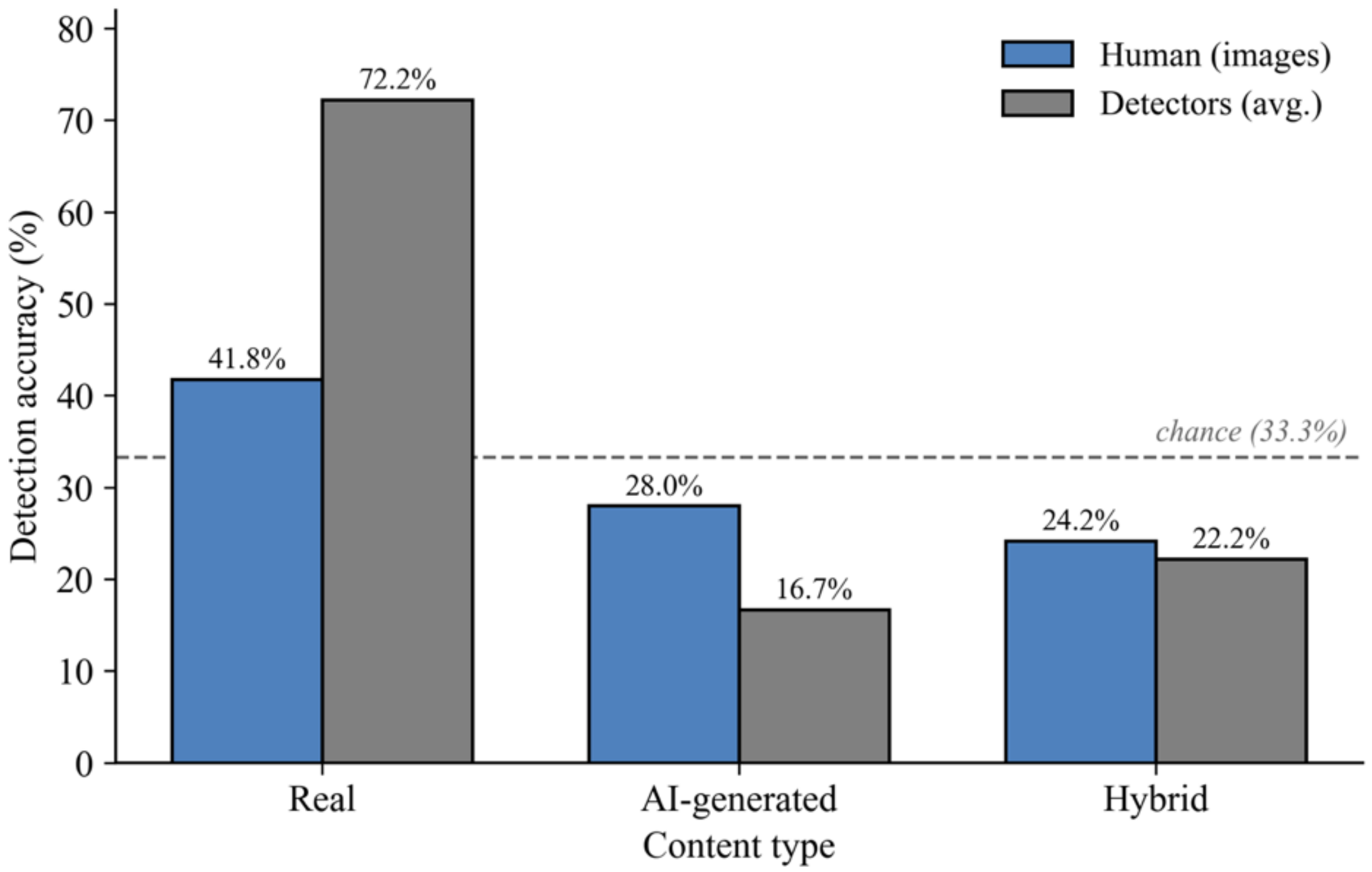

**Fig. S2. Human versus machine detection by condition.** Detection accuracy for human participants (images only) and for three open-source AI-image detectors (averaged), by content type. The dashed line marks chance (33.33%). Neither humans nor detectors reliably identify hybrid content.